# NATURE-3B

# 'SAVIN'

***S**calable, **A**uditable, **V**alued **I**mpacts on **N**ature*

Nature-3B

Benchmarks • Bonds • Banks

Funded by
the European Union

| | |
|---|---|
| **Author** | **Andreas Hoepner (andreas.hoepner@ucd.ie)**<br>**Fabiola Schneider (fabiola.schneider@ucd.ie)** |
| **Project Title** | NATURE-3B: Including Nature in Decision Making of Central Banks, Investment Benchmarks & Bond Issuers |
| **Project Number** | 101182455 |
| **Call** | HORIZON-CL6-2024-BIODIV-01 |
| **Topic** | HORIZON-CL6-2024-BIODIV-01-4 |
| **Project Start Date** | 1st January 2025 |
| **Duration** | 36 months |
| **Abstract** | This report introduces SAVINs – Scalable, Auditable, Valued Impacts on Nature – a mechanism developed within the Nature-3B project for converting the contractually verified performance embedded in sustainability-linked debt instruments into tradeable nature credits.<br>The concept rests on a simple observation: sustainability-linked loans (SLLs) and sustainability-linked bonds (SLBs) already produce audited, priced nature impacts as a by-product of their contractual structure. SAVINs generate additional value by recognising these achieved impacts as tradeable nature credits. |
| **Keywords** | SAVIN; Nature credits; Sustainability linked debt instruments; SLB; Sustainability linked loans; SLL. |

Funded by the European Union. Views and opinions expressed are however those of the author(s) only and do not necessarily reflect those of the European Union or the European Research Executive Agency (REA). Neither the European Union nor the granting authority can be held responsible for them.

# Table of Contents

## List of Tables

## List of Figures

# Executive Summary

This report introduces SAVINs – Scalable, Auditable, Valued Impacts on Nature – a mechanism developed within the Nature-3B project for converting the contractually verified performance embedded in sustainability-linked debt instruments into tradeable nature credits.

The concept rests on a simple observation: sustainability-linked loans (SLLs) and sustainability-linked bonds (SLBs) already produce audited, priced nature impacts as a by-product of their contractual structure. SAVINs generate additional value by recognising these achieved impacts as tradeable nature credits.

Specifically, after a borrower achieves agreed SLL nature targets and benefits from a loan-margin step-down, the bank may sell the resulting verified nature impact as a SAVIN credit. Similarly, in the case of SLBs, issuers that offer coupon step-ups in the event of impact failure may (where the impact is achieved) sell the resulting impact as a nature credit.

The benefit lies in three properties, reflected in the acronym:

**Scalable.** The mechanism provides monetary incentives (i) to banks to scale sustainability-linked lending and (ii) to issuers to scale SLB issuance.

**Auditable.** The audit of a SAVIN is seamless in two respects: it is paid for within the SLB/SLL itself, and the link to cost of debt balances incentives. Investors in SLBs and banks in SLLs have a financial incentive to police whether the impact is actually achieved, rather than merely marketed - a weakness observed in voluntary carbon credits.

**Valued.** The step-down or step-up, taken in relation to the loan or issuance amount, provides an instant market price for the impact.

# 1. Introduction

Sustainability-linked debt and nature credit markets have both evolved, but they have largely developed along separate tracks. As such, rather than establishing a new standalone process for generating nature credits, SAVIN (Scalable, Auditable, Valued Impacts on Nature) introduces a new approach: allowing independently verified nature outcomes delivered under the contracts of Sustainability-Linked Loans (SLLs) and Sustainability-Linked Bonds (SLBs) to be recognised and issued as transferable SAVIN credits.

Nature credits are emerging as a market-based instrument for channelling private capital into biodiversity and ecosystem restoration: quantifiable units representing verified nature positive outcomes that can be registered, traded and used by companies, investors and public authorities. The market is, however, at an early stage. Nature restoration and protection in the EU still relies predominantly on public funding, and the sums involved fall well short of what is needed: the European Commission estimates that around EUR 65 billion is required annually for biodiversity investment in the EU, against a commitment to dedicate 10% of the EU budget to biodiversity in 2026–2027[1,2].

Policy momentum is nonetheless building. On 7 July 2025 the European Commission published its Roadmap towards Nature Credits, setting out a staged plan – including an expert group, methodologies, and governance – to establish a credible nature credit system in the EU[3]. Early reporting from the expert group's work identifies integrity safeguards as a central challenge facing the nascent market[4].

The design of any new nature credit market must reckon with the documented shortcomings of the voluntary carbon market (VCM). These are well known: verification arrangements in which auditors are selected and paid by the parties whose impact they certify, creating conflicts of interest; over-crediting and doubts about additionality, with impacts marketed rather than demonstrably achieved; opaque and unstable pricing; and the resulting collapse in buyer confidence and reputational risk for participants. As such, a nature credit market that simply replicates the VCM's verification and valuation architecture risks importing these failures into an asset class where measurement is, if anything, harder still.

---

[1] European Commission (2025) *Roadmap towards Nature Credits*. Available at: https://eur-lex.europa.eu/legal-content/EN/ALL/?uri=comnat:COM_2025_0374_FIN

[2] European Commission (2026) *Green budgeting*. Available at: https://commission.europa.eu/strategy-and-policy/eu-budget/performance-and-reporting/horizontal-priorities/green-budgeting_en

[3] European Commission (2025) *Roadmap towards Nature Credits*. Available at: https://eur-lex.europa.eu/legal-content/EN/ALL/?uri=comnat:COM_2025_0374_FIN

[4] https://eu.bellona.org/2026/04/09/takeaways-from-the-expert-group-meeting-on-nature-credits/

This is the gap the Nature-3B project seeks to address on the supply side of the nature credit market: the creation of credible, verified units. The ambition is to scale the supply of nature credits (and impact) while avoiding the known challenges of the VCM. SAVIN achieves this by anchoring the creation, verification, and pricing of nature credits in the contractual machinery of sustainability-linked debt, where audits are already paid for within the instrument, counterparties have a pecuniary stake in genuine achievement, and the financial adjustment supplies an instant market price.

# 2. Sustainability-Linked Debt and the SAVIN Framework

Unlike green loans and green bonds, which are use-of-proceeds instruments requiring funds to be allocated to specified eligible projects, sustainability-linked instruments are performance-based. Funds may therefore be used for general purposes, provided the borrower or issuer commits at the outset to achieving predefined Sustainability Performance Targets (SPTs), measured through one or more Key Performance Indicators (KPIs). These targets form part of the instrument's contractual terms and are independently verified on specified observation dates throughout its lifetime. Their achievement then determines the change in the cost of debt. For a detailed discussion contrasting the differences between green and sustainability-linked instruments, see the appendix.

This contractual structure provides the foundation for SAVIN. By using sustainability-linked loans and sustainability-linked bonds, nature performance targets can be specified, priced, and built directly into the contract as covenants at the time of financing.

## 2.1. SAVIN Creation: Sustainability-linked Loan Process

In an SLL, the borrowing terms are directly linked to the achievement of predefined SPTs agreed by the lender and borrower at the outset of the loan. Where the agreed targets are achieved, the borrower typically benefits from a reduction in the loan’s interest margin. Conversely, failure to achieve the targets results in no pricing adjustment; the loan continues as normal and needs to be repaid when due. SAVIN creation under an SLL follows the process below:

1. The borrower contractually commits to achieving a defined impact via covenants with sustainability KPIs, which are linked to a financial reward (e.g. a change in the interest rate or loan margin).

2. The borrower achieves the impact target, reports on it, and has it verified.

3. The borrower receives the financial reward as contracted through a step-down in the loan’s interest margin.

4. The bank can then generate additional value by selling the verified nature impact as a SAVIN credit.

This mechanism makes investment in nature financially attractive for both borrowers and banks. The borrower benefits from cheaper financing costs and the bank benefits from being able to sell the nature credit.

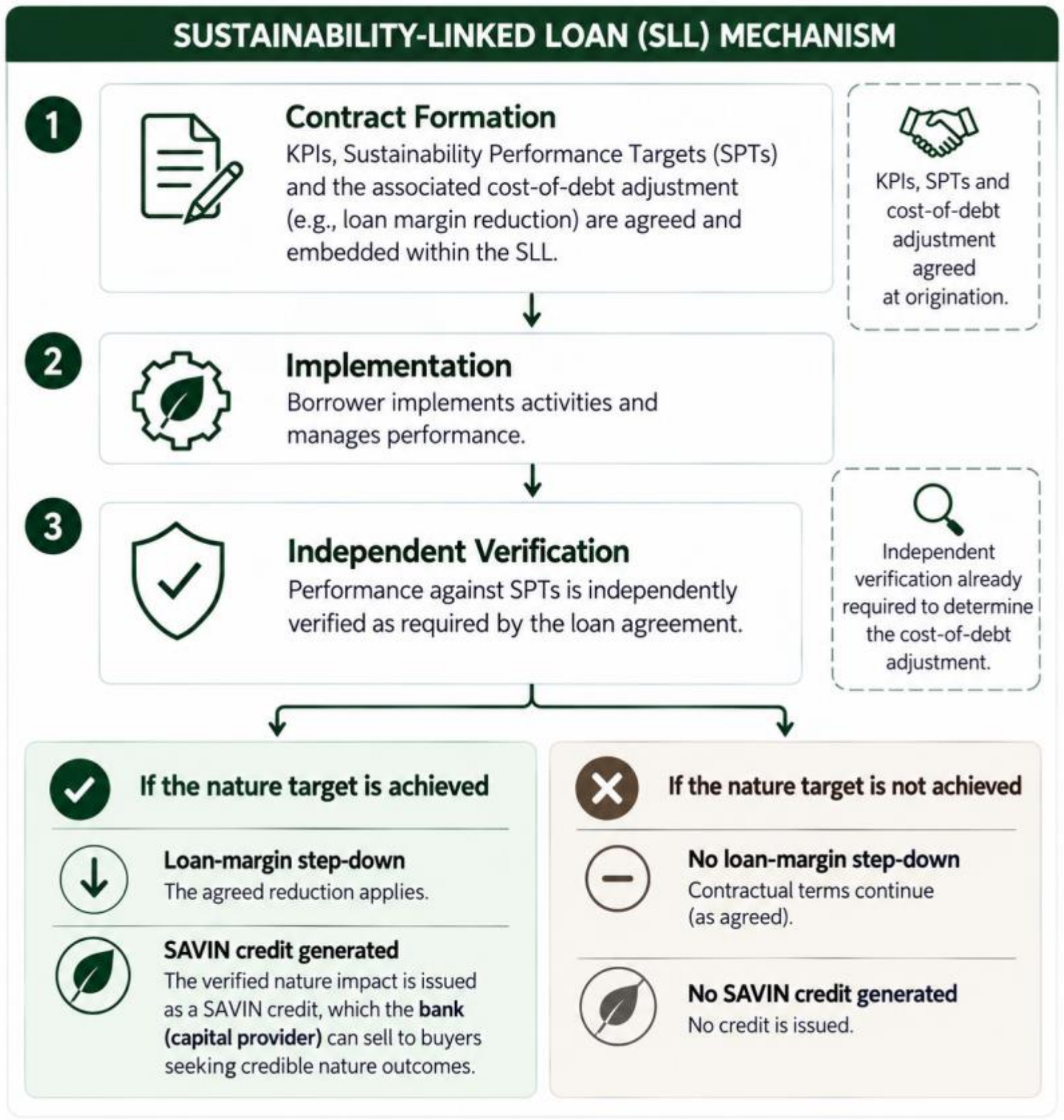

*Figure 1: SAVIN framework for Sustainability-Linked Loans*

## 2.2 SAVIN Creation: Sustainability-Linked Bond (SLB) Process

SLBs apply the same performance-based principle within the bond market. However, instead of a reduction in cost of debt upon achievement, as in SLLs, the bond’s coupon does not increase if the SPTs are achieved. If the SPTs are missed, the coupon increases through a contractual step-up mechanism, thereby increasing the coupon payments received by investors. SAVIN creation under an SLB follows the process below:

1. The issuer contractually commits to achieving a defined impact via covenants with sustainability KPIs, which are linked to a coupon step-up if the target is missed.

2. The issuer reports on performance and has it independently verified to determine whether the impact target has been achieved.

3. Upon verification that the target has been achieved, the issuer avoids the contractual coupon step-up.

4. The issuer can then sell the verified nature impact as a SAVIN credit.

This mechanism makes investment in nature financially attractive for both issuers and investors. The issuer benefits from avoiding the coupon step-up when impact targets are achieved, enabling them to generate additional value by selling the SAVIN credit. Investors, meanwhile, benefit from the potential for increased coupon payments if the issuer fails to achieve the agreed targets.

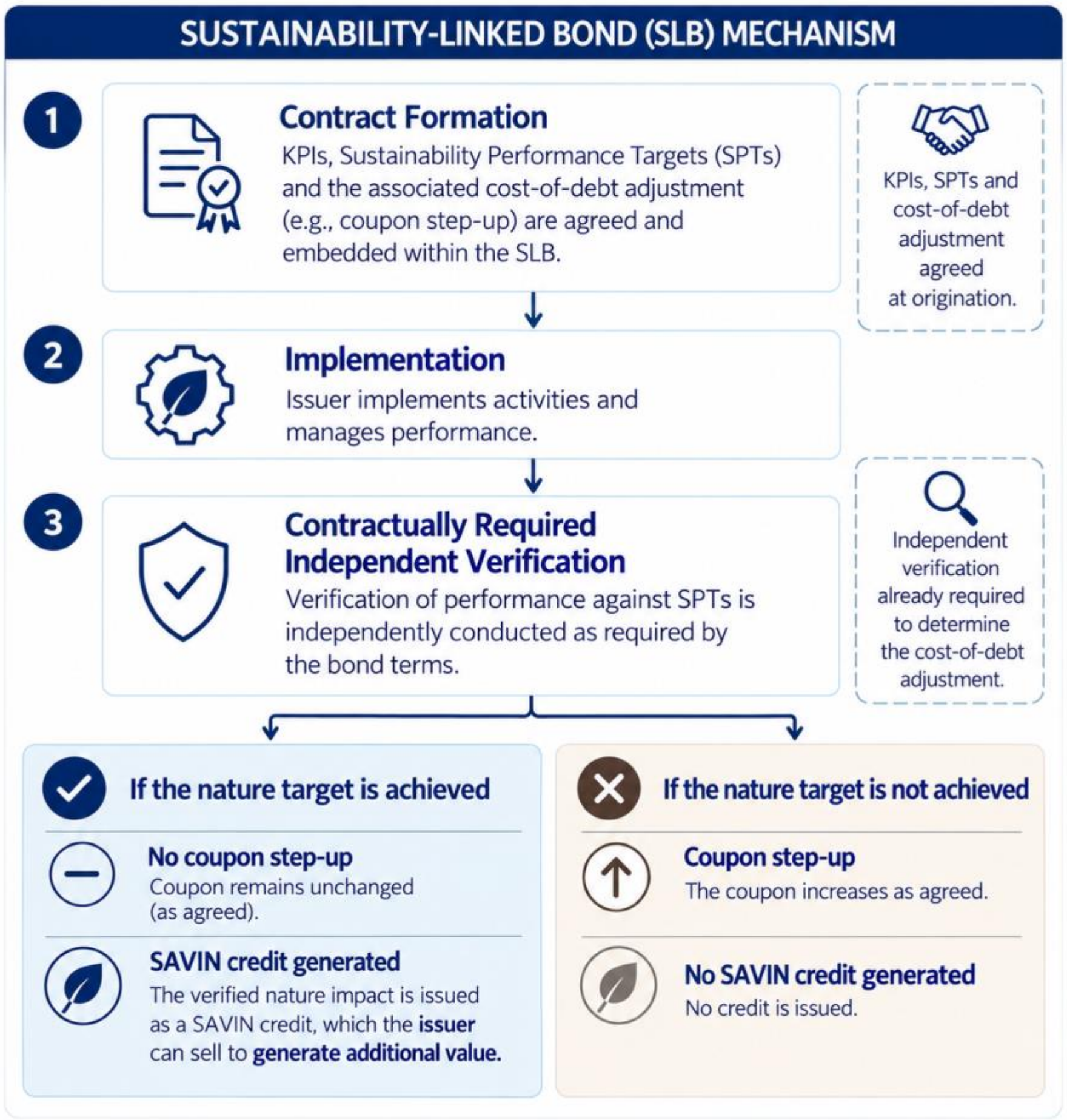

*Figure 2: Operational mechanism of the SAVIN framework for Sustainability-Linked Bonds.*

Following stakeholder consultation, including discussions with DG ENV, certification could possibly form an explicit part of the SAVIN process, as shown in Figure 3. One potential entry point is at origination, where certification requirements could be established alongside the financial contract, including the assessment of project design and expected nature outcomes against an appropriate methodology or standard. The resulting nature outcomes would then be monitored and independently verified before being recognised as SAVIN credits. Implementing this approach may require organisations with expertise spanning both nature-related impacts and sustainability-linked financial instruments[5].

[5] Organisations like the Climate Bonds Initiative (CBI) and the WWF, for example, could be explored as potential contributors to the development or oversight of such an approach.

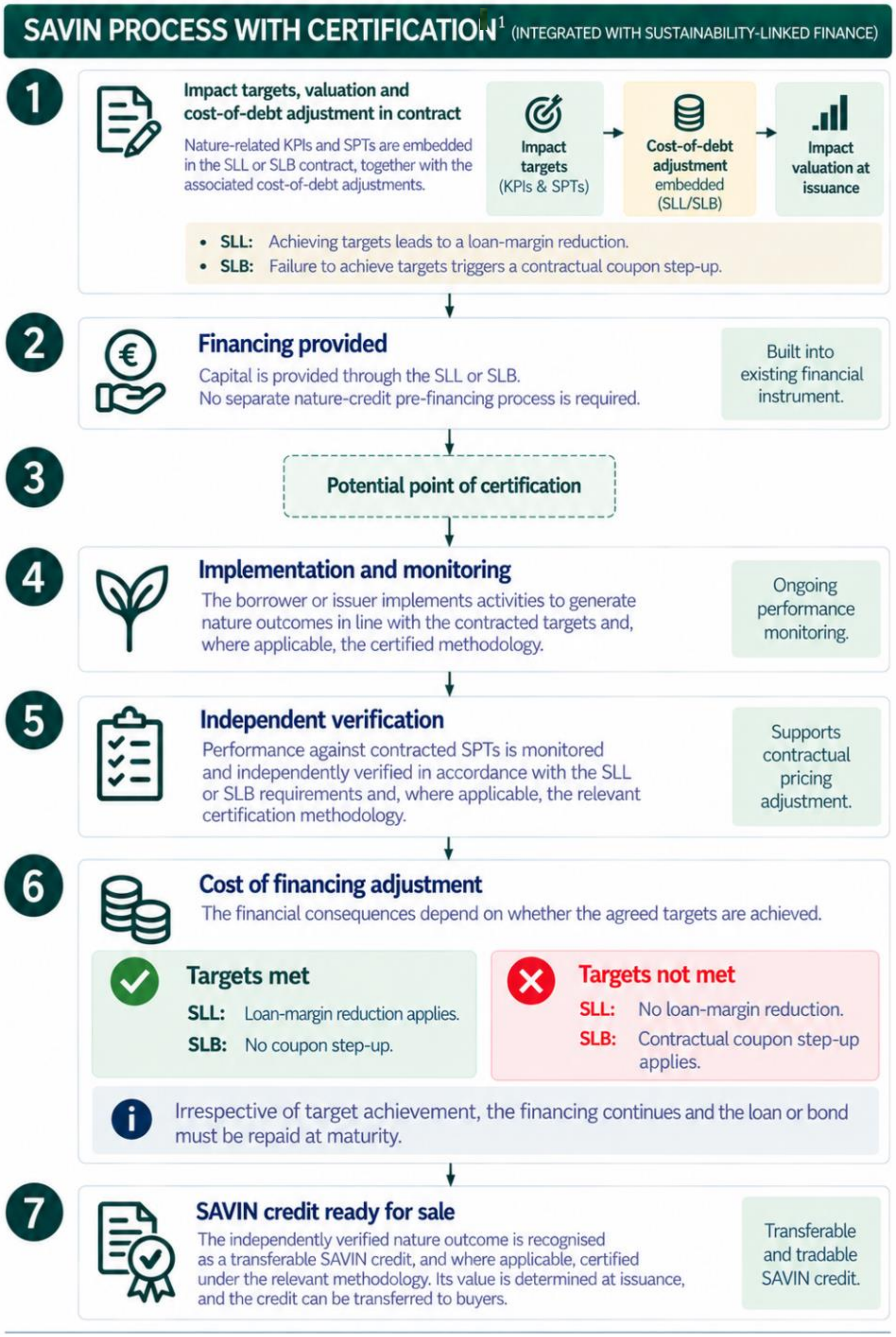

*Figure 3: Potential Integration of Certification into the SAVIN process*

# 3. Conventional vs. SAVIN Nature Credit Generation

SLLs and SLBs link financing terms to predefined and independently verified SPTs, embedding measurable performance, verification, and financial incentives within a single contractual structure. By contrast, conventional nature credit markets generally require separate arrangements for financing, monitoring, verification, governance, and issuance.

Although methodologies differ across schemes, most conventional nature credit systems follow a broadly similar sequence of activities. Nature-positive interventions must first be financed, then implemented, monitored, independently verified, and afterwards priced, before tradeable credits can be sold. Each stage introduces additional costs and risks for project developers and capital providers, including upfront financing requirements, monitoring and verification costs, uncertainty over project delivery and pricing – with the very real possibility that the project ultimately fails to satisfy the requirements for nature credit issuance or the anticipated pricing. As a result, the capital provider is exposed to the risk of a partial or total loss of the investment.

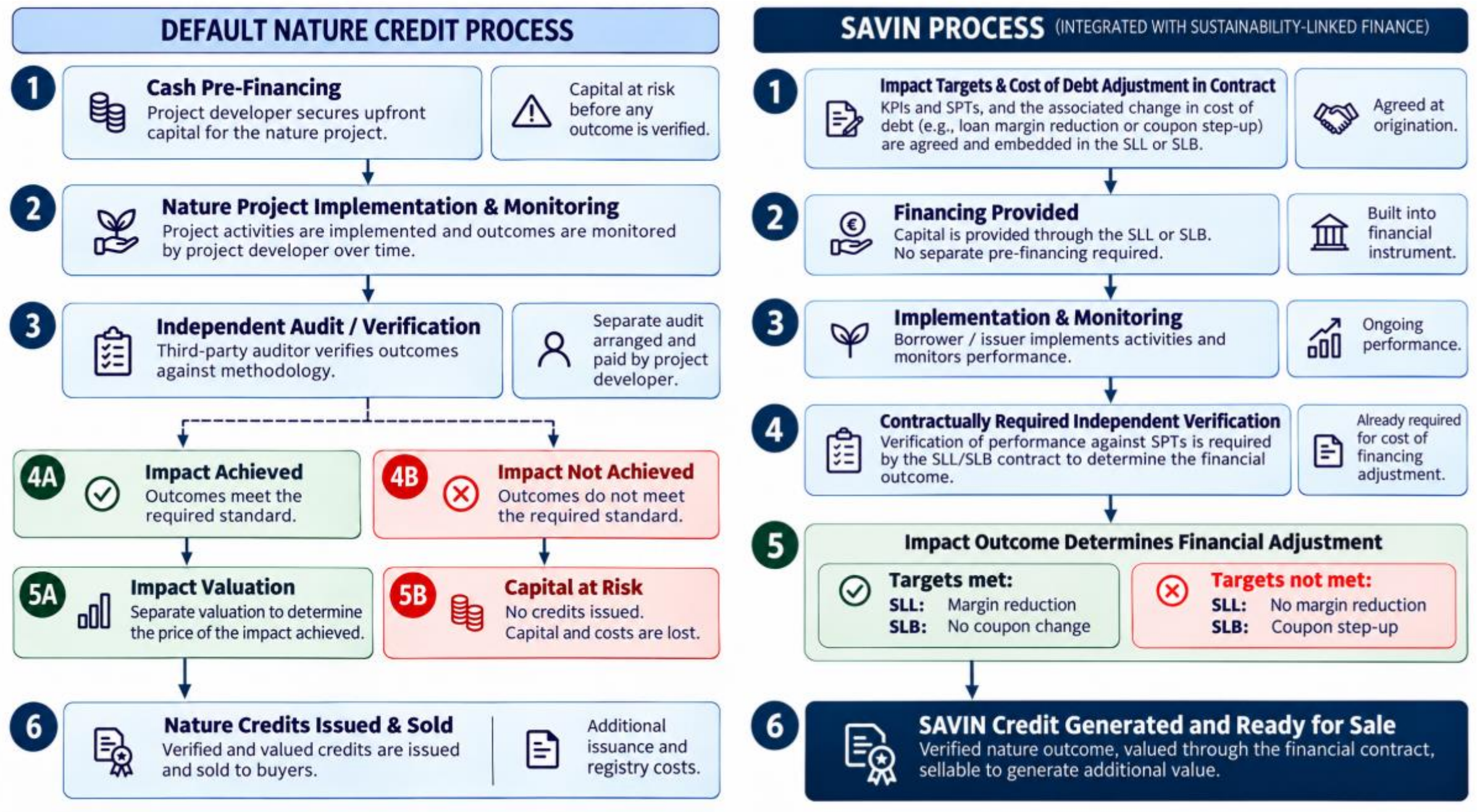

*Figure 4: Comparison of the conventional nature credit process with the SAVIN approach (potential certification step omitted for simplicity)*

The SAVIN approach thus comes with a range of benefits, which ultimately should allow for scaling impacts on nature.

In the conventional nature credit process, auditing and valuation are procured separately, imposing fee burdens and creating conflicts of interest, while the project developer and financier carry considerable financing risk even where the impact is achieved. Under the SAVIN process, auditing and valuation are embedded in the SLL/SLB structure itself, and the financing of the underlying activity is independent of the nature credit. Table 1 summarises the comparison and the implications for scalability.

| **Process** | **Auditing** | **Valuing** | **Financing risk** | **Scalability?** |
| --- | --- | --- | --- | --- |
| **Conventional** | Fee burden; conflicts of interest | Fee burden; conflicts of interest | Considerable, even if the impact is achieved | No: Financial risk discourages scaling; reputational risk, as audits carry financial conflicts of interest |
| **SAVIN** | Provided at no additional cost by the SLL/SLB; balanced interests | Quantified by the SLL/SLB; market pricing without conflict | Virtually none, as the SLL/SLB is independent of the SAVIN | Yes: Strong monetary incentives to scale; little reputational risk, as audits reflect balanced interests |

*Table 1. Comparison of the conventional and SAVIN nature credit processes and effect on scalability*

## 3.1 Financing Risk

Conventional nature credit approaches usually require dedicated financing arrangements and carry the risk that, despite significant expenditure, no credits are ultimately produced. This means whoever provided the financing upfront risks losing their investment.

SAVIN ensures that nature credit generation is independent of the underlying financing. If the nature impact is not achieved, the debt instrument continues under its existing contractual terms and the loan or bond remains repayable at maturity. The repayment of the underlying financing is therefore independent of whether nature credits are generated.

## 3.2 Verification: Auditing, Credibility, and Greenwashing Risk

Verification is essential to establishing the credibility of a credit; however, it also adds costs and can create conflicts of interest where project developers select and pay the service providers responsible for verification. This arrangement may create incentives for service providers to approve credits rather than reject them, particularly where their continued business depends on these project developers[6]. Concerns have been raised about potential conflicts of interest where project developers appoint and pay for their own third-party verifiers who have no incentive to prove the impact was not achieved.

High-profile controversies surrounding projects such as the Kariba REDD+ project and C-Quest Capital have intensified scrutiny of verification and governance arrangements within voluntary carbon markets. Independent studies have documented widespread over-crediting in first-generation REDD+ projects, while investigations into C-Quest Capital highlighted alleged fraud and failures in project verification[7,8]. As the International Organization of Securities Commissions (IOSCO) highlights, “the fee model for carbon credit ratings and data products may also impact potential conflicts of interest [...] due to the financial incentive that the rating or data product provider may have to provide favourable ratings and data products to its client”[9].

---

[6] World Economic Forum (2025) *Why conflict of interest is the hidden detail holding back nature investment*. Available at: https://www.weforum.org/stories/2025/05/why-conflict-of-interest-is-the-hidden-detail-holding-back-nature-investment/

[7] Swinfield, T., et al. *Learning lessons from over-crediting to ensure additionality in forest carbon credits*. Nat Commun 17, 3944 (2026). https://doi.org/10.1038/s41467-026-71552-3

[8] https://www.justice.gov/usao-sdny/pr/us-attorney-announces-criminal-charges-multi-year-fraud-scheme-market-carbon-credits and https://www.reuters.com/sustainability/cop/carbon-offset-firm-south-pole-cuts-ties-with-zimbabwe-forest-project-2023-10-27/

SAVINs, on the other hand, proposes building upon established sustainability-linked debt instruments (SLLs and SLBs). These instruments exist already in today’s market; no proof of concept is needed – issuers and banks have experience with these types of financing, as well as the verification and pricing that are inherently embedded in their legally enforceable contracts.

Under SAVIN, verification is already required by the underlying sustainability-linked finance contract, and the verified outcome directly determines contractual financial rewards or costs. In this way, linking performance to the cost of debt helps balance incentives. Banks have a financial interest in accurately determining whether a borrower has missed its target, since failure to achieve it prevents the agreed interest rate reduction. Similarly, bond investors benefit from accurate verification where failure by the issuer triggers a contractual coupon step-up.

## 3.3 Pricing and Valuing Impact

Valuation is necessary for establishing the price of a credit; however, as with verification, it also adds costs and can create conflicts of interest where service providers are selected and paid by project developers who benefit from a large market and have little incentive to reject credits[10].

Assigning a financial value to nature outcomes – and the credits that represent them – is a key challenge for nature credit markets. The financial terms negotiated within the SLL or SLB provide a valuation for the SAVIN credit generated from the contracted nature impact.

For an SLL, this is reflected in the agreed reduction in the loan margin, while for an SLB it is reflected in the avoided coupon step-up. The impact is thereby market-priced at issue, known in advance and written into the covenant. No additional cost for valuation is incurred as it is embedded in the sustainability-linked debt instrument.

[9] International Organization of Securities Commissions (2023) *Voluntary Carbon Markets Consultation Report*. Available at: https://www.iosco.org/library/pubdocs/pdf/IOSCOPD749.pdf

[10] World Economic Forum (2025) *Why conflict of interest is the hidden detail holding back nature investment*. Available at: https://www.weforum.org/stories/2025/05/why-conflict-of-interest-is-the-hidden-detail-holding-back-nature-investment/

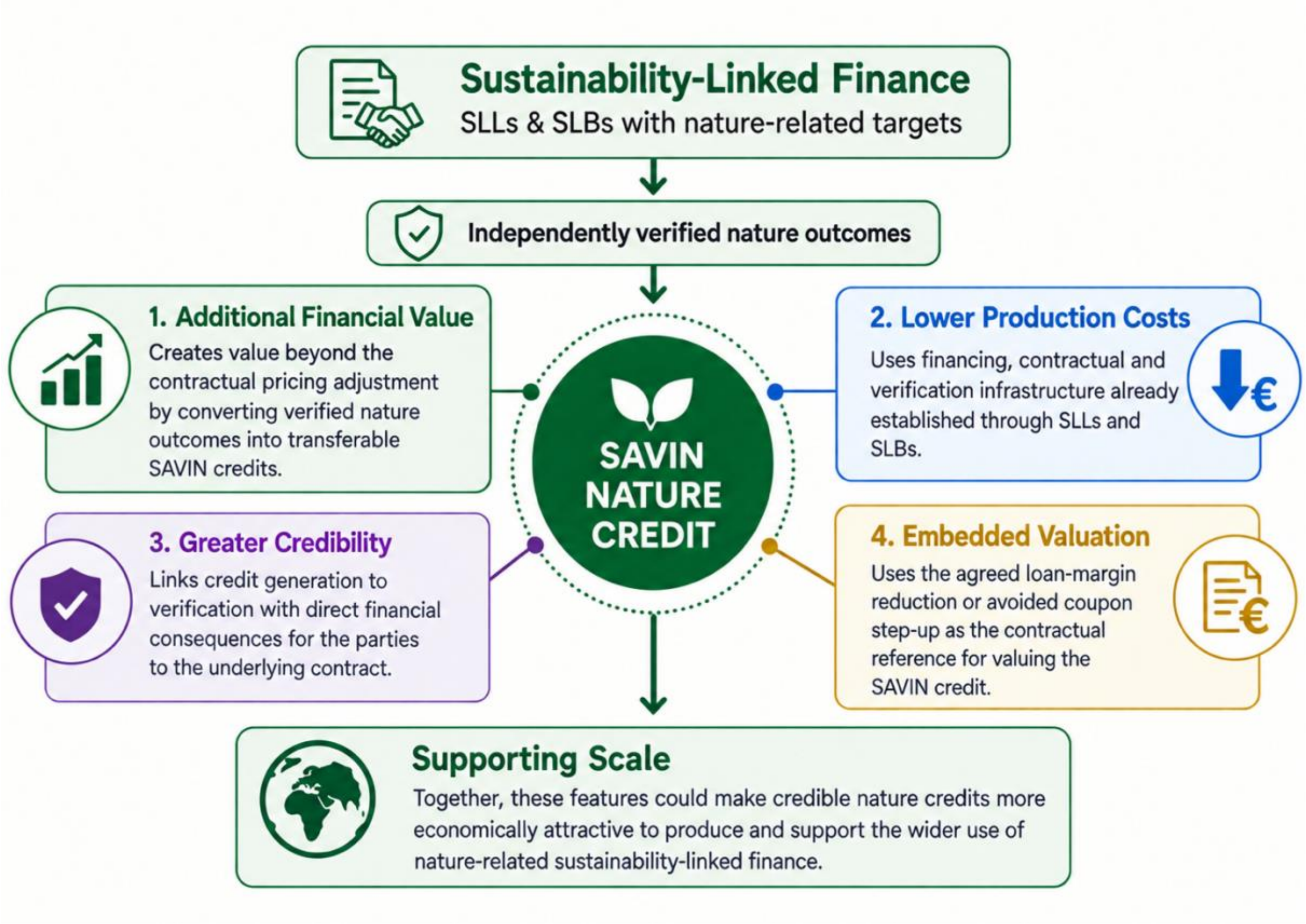

*Figure 5: Value proposition of the SAVIN framework*

# 4. Market Momentum

Different types of firms rely on different forms of financing. Which route suits a firm likely depends on its size, maturity, market environment, and industry. The following provides some insights from the existing SLL and SLB markets.

## 4.1 SLLs and Agrifood Finance

The agrifood sector provides a useful illustration of where SAVINs could be applied. The sector has clear exposure to nature and potential for positive impacts on nature yet remains politically difficult to address via regulation.

According to the 2026 Food and Agriculture Organization of the United Nations (UN FAO) report *“Integrating Sustainability-Linked Loans into Agrifood Finance: Opportunities and Challenges”*, sustainable loans (encompassing loans labelled green, social, or sustainability-linked) account for approximately a third of global syndicated bank lending[11]. Since their introduction in 2017, SLLs have grown rapidly to become the second most common sustainable debt instrument after green bonds. Figure 6 shows the development of the global sustainable debt market with SLL issuance peaking at over USD 600bn in 2021. The peak is followed by a slowdown matching an overall trend in syndicated bank lending, partially related to higher interest rates.

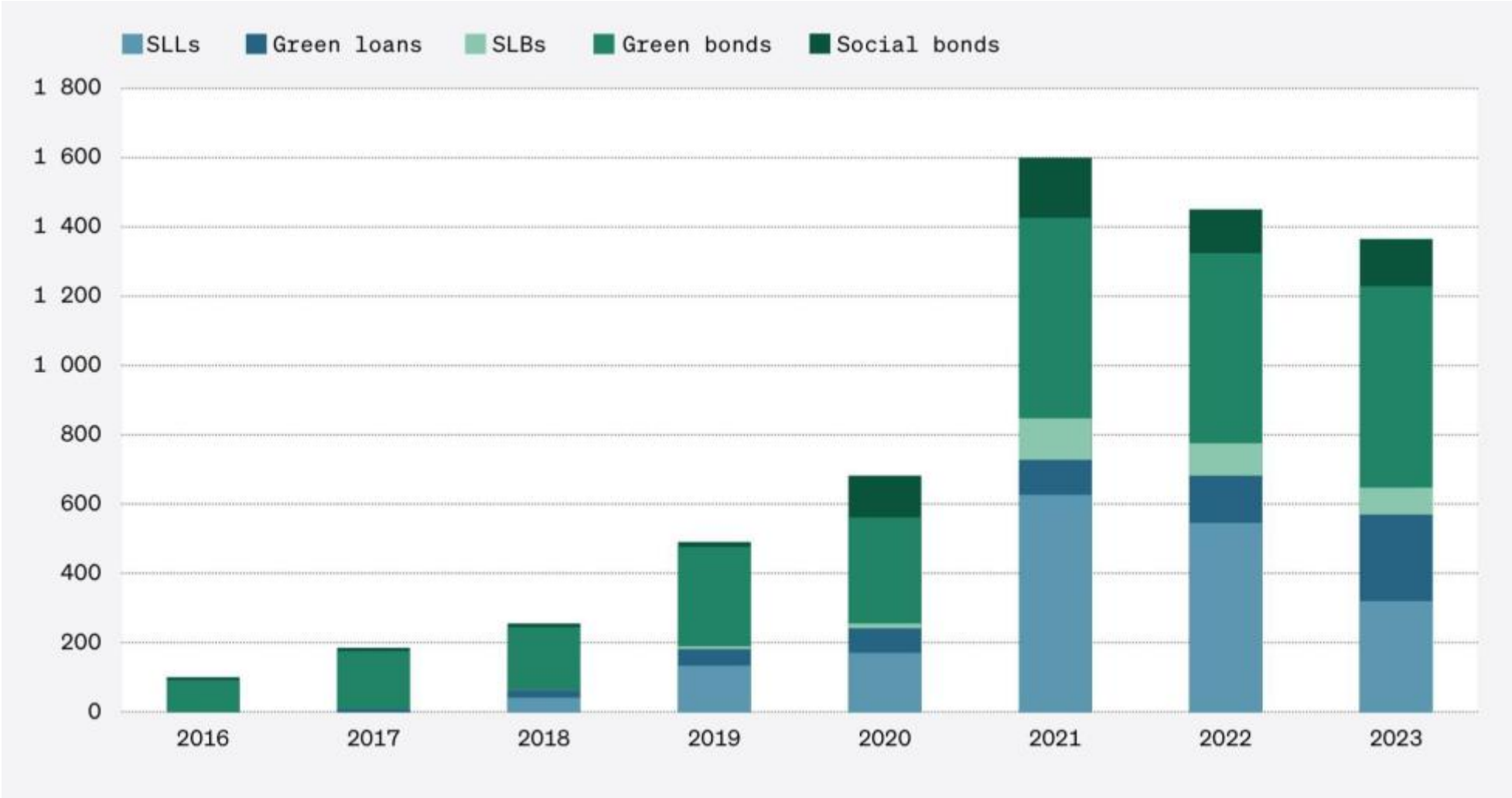

*Figure 6: Global sustainable debt market, 2016–2023 (total issuance, USD billion)*[12]

The agrifood sector accounts for around 5% of global SLL issuance by 2023. The FAO and European Bank for Reconstruction and Development (EBRD) attribute growth to the suitability of SLLs for agrifood systems. Agrifood businesses frequently rely on working capital financing, making use-of-proceeds instruments less suitable than performance-based financing mechanisms.

The report highlights considerable untapped potential, particularly in emerging markets and developing economies. Agrifood SLLs are currently concentrated in Western Europe (61%) and the Asia-Pacific region (20%).

Sustainability improvements in agrifood systems are often delivered across entire supply chains – through changes in farming practices, sourcing, processing, and logistics – rather than through a single, discrete investment project. The sustainability performance targets are often environmental, with biodiversity and forest preservation so far accounting for just 1% of KPIs – illustrating the considerable scope for expanding nature-focused targets within an already existing market. Figure 7 provides an overview of KPIs used in agrifood SLLs (2017–2023).

[11] Benitez, M., et al., 2026. *Integrating sustainability-linked loans into agrifood finance – Opportunities and challenges.* Directions in Investment No. 15. Rome, FAO. https://doi.org/10.4060/cd9353en

[12] Benitez, M., et al., 2026. *Integrating sustainability-linked loans into agrifood finance – Opportunities and challenges.* Directions in Investment No. 15. Rome, FAO. https://doi.org/10.4060/cd9353en

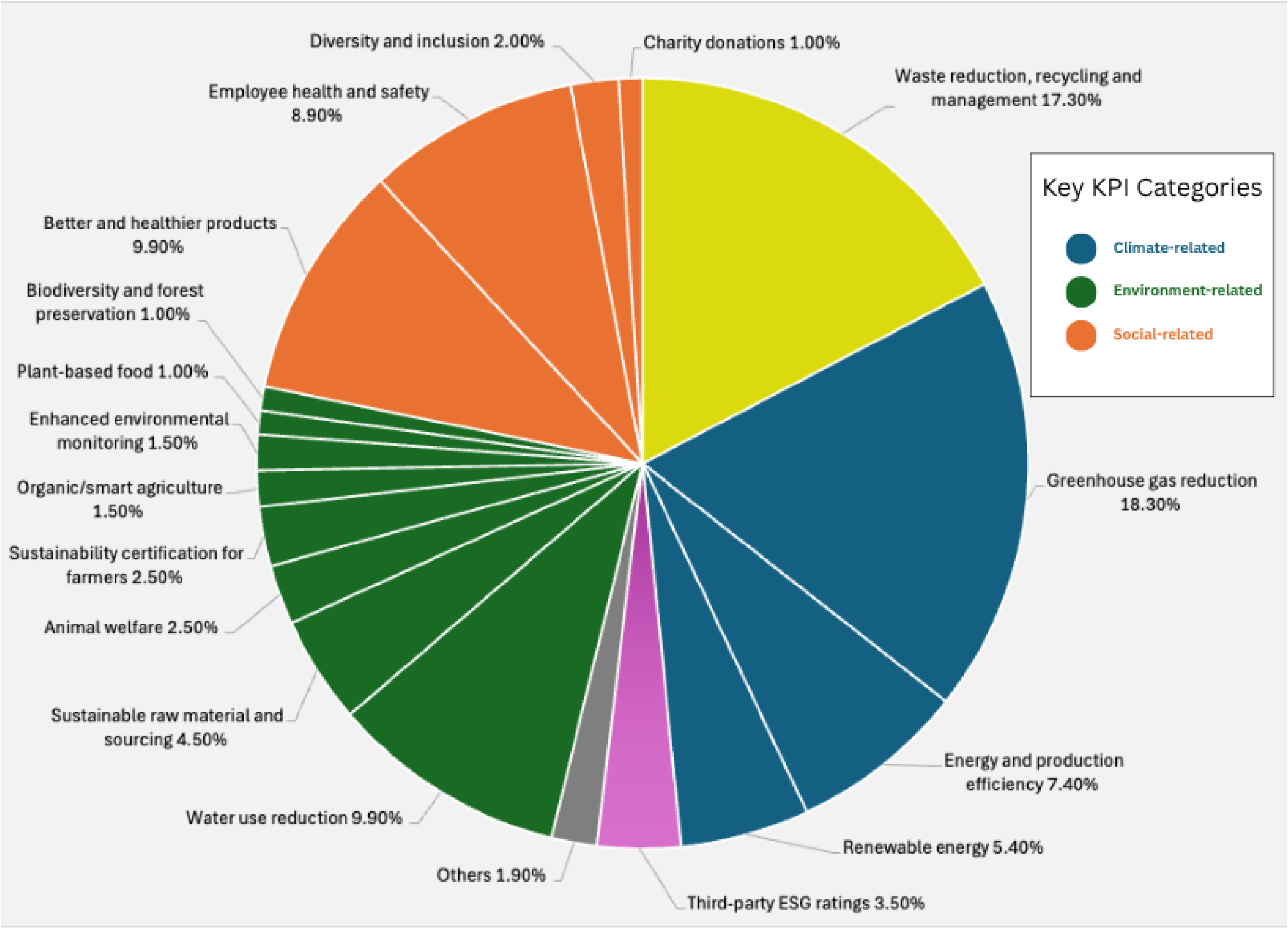

*Figure 7: Key performance indicators (KPIs) in agrifood SLLs (2017–2023)*[13]

Climate-related KPIs form the largest category for Agrifood SLL KPIs, representing over 30% of targets between 2017 and 2023 (Figure 7). However, SLLs are already incorporating a range of KPIs related to environment (24.4%) with 6.5% related to agriculture (organic/smart agriculture, sustainability certification for farmers, and animal welfare) and 1% related to biodiversity and forestry preservation, providing evidence of an existent market for nature-related performance targets.

[13] Derived from Benitez, M., et al., 2026. *Integrating sustainability-linked loans into agrifood finance – Opportunities and challenges.* Directions in Investment No. 15. Rome, FAO. https://doi.org/10.4060/cd9353en

The following are some examples of SLLs in the agrifood market.

**Musim Mas (August 2024).** The palm oil group signed its inaugural SLL, converting a EUR 150 million revolving credit facility with Rabobank as sustainability coordinator and together with HSBC as lender. The facility is anchored on three KPIs: maintaining a deforestation-free palm oil supply chain, Roundtable on Sustainable Palm Oil (RSPO) certification of independent smallholders, and training of independent smallholders. Annual external verification is structured in line with the Loan Market Association (LMA) Sustainability-Linked Loan Principles[14].

**Youran Dairy (April 2025).** One of China's largest dairy farming groups committed to a USD 150 million SLL in partnership with Rabobank, extending sustainability-linked lending into large-scale Asian dairy production. Through this loan, Youran Dairy aims to progress initiatives like constructing low-carbon dairy farms, applying clean energy, and promoting sustainable forage grass cultivation[15].

**Japfa (June 2025).** The industrialised agrifood group secured a USD 150 million SLL, jointly coordinated by DBS Bank and Rabobank[16]. The facility is tied to three core environmental and social KPIs: minimising freshwater use and wastewater discharge through water recycling, phasing out coal dependencies for cleaner energy solutions, and improving community access to nutritious protein while fighting childhood stunting[17]. However, environmental groups criticised the loan for omitting

[14] Musim Mas (2024) *Musim Mas signs its first sustainability-linked loan with Rabobank and HSBC Bank*. Available at: https://www.musimmas.com/resources/news-releases/musim-mas-signs-its-first-sustainability-linked-loan-with-rabobank-and-hsbc-bank/

[15] Rabobank (2025) *One step ahead in carbon reduction: Youran’s USD 150m sustainability linked loan*. Available at: https://www.rabobank.com/about-us/impact/article/011469603/one-step-ahead-in-carbon-reduction-yourans-usd-150m-sustainability-linked-loan

[16] DBS (2025) *JAPFA Ltd secures USD 150 million sustainability-linked loan from DBS and Rabobank; affirms its commitment to environmental and social goals*. Available at: https://www.dbs.com/newsroom/Japfa_Ltd_secures_US150_million_Sustainability_Linked_Loan_from_DBS_and_Rabobank_affirms_its_commitment_to_environmental_and_social_goals

[17] DBS (2025) *JAPFA Ltd secures USD 150 million sustainability-linked loan from DBS and Rabobank; affirms its commitment to environmental and social goals*. Available at: https://www.dbs.com/newsroom/Japfa_Ltd_secures_US150_million_Sustainability_Linked_Loan_from_DBS_and_Rabobank_affirms_its_commitment_to_environmental_and_social_goals

targets on deforestation-risk commodities, questioning the ambition and relevance of the chosen KPIs[18].

**Ülker Bisküvi (April 2023).** EUR 75 million in financing was provided by the EBRD to Ülker Bisküvi, one of Türkiye’s largest food manufacturers. The loan formed part of a larger financing package and linked borrowing costs to the achievement of predefined SPTs. The transaction included four environmental KPIs covering operational greenhouse gas emissions (Scope 1 and 2), value-chain emissions (Scope 3), water-use intensity, and waste recycling ratios. Progress against these targets is independently verified on an annual basis, with the loan margin adjusted according to the company’s performance[19].

Notably, most sustainability-linked instruments contain multiple SPTs. This means that incorporating a nature-related KPI would not require replacing existing climate targets but could instead complement them within the same instrument.

Although SLLs have expanded rapidly, several barriers continue to limit their wider adoption. For borrowers, sustainability performance targets require investment in data collection, monitoring, and verification, while lenders incur additional transaction and structuring costs. At the same time, the financial incentives associated with SLLs are often relatively modest, reducing their attractiveness compared with conventional financing. These limitations highlight the need for mechanisms that can generate additional value from the same sustainability outcomes without increasing monitoring or verification requirements.

The Monetary Authority of Singapore (MAS) directly mitigates these cost barriers through the MAS Sustainable Loan Grant Scheme (SLGS)[20], providing a dedicated state-backed subsidy aimed entirely at absorbing the compliance and framework overhead of sustainable lending. The scheme offsets the administrative burden by covering up to S$125,000 in expenses for external validation,

[18] Eco-Business (2025) *Agri-food giant Japfa’s new sustainability-linked loan overlooks deforestation risk: NGOs*. Available at: https://www.eco-business.com/news/agri-food-giant-japfas-new-sustainability-linked-loan-overlooks-deforestation-risk-ngos/

[19] Benitez, M., et al., 2026. *Integrating sustainability-linked loans into agrifood finance – Opportunities and challenges.* Directions in Investment No. 15. Rome, FAO. https://doi.org/10.4060/cd9353en

[20] Monetary Authority of Singapore (2023) *Sustainable Loan Grant Scheme*. Available at: https://www.mas.gov.sg/schemes-and-initiatives/sustainable-loan-grant-scheme

second-party opinions, and impact reporting. To further encourage adoption, MAS has extended this framework through 31 December 2028 alongside the Sustainable Bond Grant Scheme (SBGS)[21] for debt issuances, while Enterprise Singapore offers a separate Sustainability Reporting Grant[22] covering up to 30% of data disclosure costs.

## 4.2 SLB Examples with Potential SAVIN Application

The bond market provides the template for the issuer side of SAVIN. Enel pioneered the sustainability-linked bond format in 2019, with the proceeds allocated to general corporate purposes. The bond included a KPI based on renewable installed capacity, with a sustainability performance target requiring the share of renewables in installed capacity to equal or exceed 55% by 31 December 2021, as confirmed by an external verifier, and a coupon adjustment of +25 basis points upon non-satisfaction of the target condition[23].

Every element of the SAVIN mechanism is visible in this structure: an externally verified performance target written into the bond's terms, and a priced consequence – the 25 basis point step-up – that both enforces the commitment and values it. Where such a target concerns nature and is achieved, the avoided step-up quantifies the impact the issuer could sell as a SAVIN.

The following is an example of an SLB related to nature.

**Natura Cosméticos S.A. (June 2024).** Natura issued ‘NATUA3’, a BRL 1.326 billion (approximately EUR 224 million) sustainability-linked debenture maturing on 15 June 2029, bearing interest at the Brazilian interbank deposit rate (DI) plus 1.20%[24]. The instrument is governed by Natura’s Sustainability-Linked Bond Framework, which is aligned with the International Capital Market Association (ICMA) Sustainability-Linked Bond Principles and requires annual reporting and independent verification of sustainability performance. One of the SPTs commits Natura to increasing the number of Amazon bioingredients sourced through its value chain from 44 in 2023 to 49 by 2027[25].

---

[21] Monetary Authority of Singapore (2023) *Sustainable Bond Grant Scheme*. Available at: https://www.mas.gov.sg/schemes-and-initiatives/sustainable-bond-grant-scheme

[22] Enterprise Singapore (2025) *Sustainability Reporting Grant*. Available at: https://www.enterprisesg.gov.sg/financial-support/sustainability-reporting-grant

[23] https://www.enel.com/content/dam/enel-common/press/en/2019-September/SDG%20bond%20ENG%20(003).pdf

[24] Natura RI (2026) *Indebtedness*. Available at: https://ri.natura.com.br/en/capital-markets/indebtedness/

Figure 8 shows the SLB market split by industry and highlights that consumer goods are the biggest sector.

The direction of travel is towards nature. In June 2024 ICMA added biodiversity (including soil and land use), circular economy, and water KPIs to its Illustrative KPIs Registry[26] for sustainability-linked bonds, and in June 2025 it published Sustainable Bonds for Nature: A Practitioner's Guide[27]. As nature-linked SPTs become standard, each verified and achieved target becomes a candidate impact for sale as a SAVIN.

---

[25] International Finance Corporation (2024) *50042 - Natura Bond*. Available at: https://disclosures.ifc.org/project-detail/SII/50042/natura-bond

[26] The International Capital Market Association (2024) *SLB Illustrative KPIs Registry*. Available at: https://www.icmagroup.org/assets/documents/Sustainable-finance/2024-updates/Illustrative-KPIs-Registry-June-2024.xlsx

[27] The International Capital Market Association (2025) *Sustainable Bonds for Nature: A Practitioner’s Guide*. Available at: https://www.icmagroup.org/assets/documents/Sustainable-finance/2025-updates/Sustainable-Bonds-for-Nature-A-Practitioners-Guide-June-2025.pdf

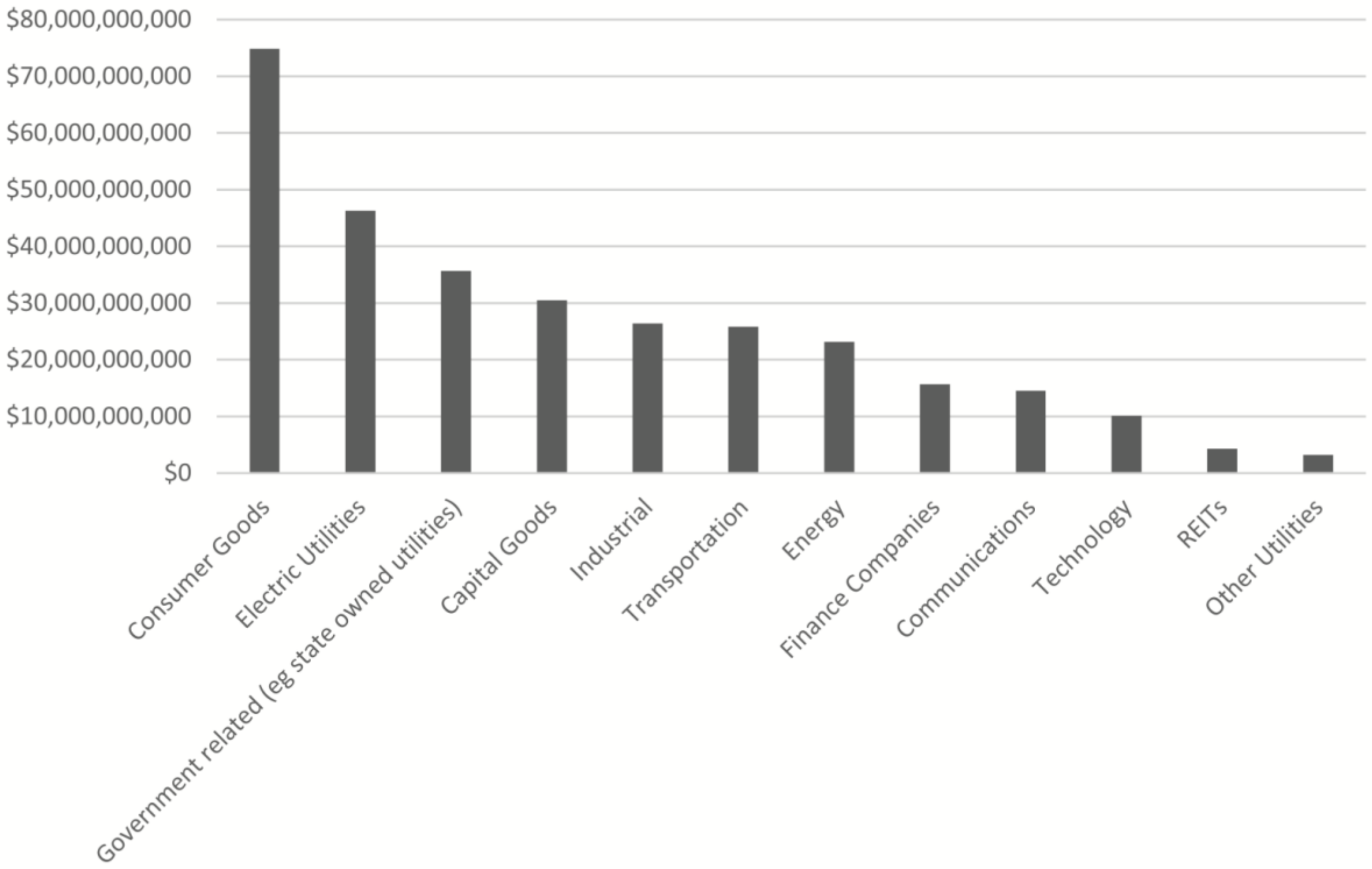

*Figure 8: Sustainability-linked bonds (SLBs), active and matured, split by industry (Data: Self-declared SLBs on Bloomberg)[28].*

While SAVINs are primarily designed for corporate bonds, it is worthwhile looking at a sovereign issuer that has taken the format towards explicit nature targets:

**Uruguay (October 2022).** Uruguay's USD 1.5 billion sovereign sustainability-linked bond is anchored on two KPIs, one of which – maintenance of native forest area relative to a 2012 baseline – is directly nature-related. The bond pioneered a two-way structure: a coupon step-up if targets are missed and a step-down if they are exceeded, with performance externally verified[29].

[28] Hoepner, A. G. F., and F. I. Schneider. 2026. “Institutional Investor Impact Across Asset Classes: Exit, Voice, and/or Denial of Unconditional (Re)financing.” Corporate Governance: An International Review, 34(6), p. 1193–1218. https://doi.org/10.1111/corg.70055.

[29] UN-REDD Programme (2024) *Innovative Financial Mechanisms for Forests Conservation: Sovereign Sustainability-linked Bonds & debt-for-nature conversions*. Available at: https://www.un-redd.org/post/innovative-financial-mechanisms-forests-conservation-sovereign-sustainability-linked-bonds

# 5. Conclusion

The SAVIN (Scalable, Auditable, Valued Impacts on Nature) framework is intended to create value by building on the processes already embedded within sustainability-linked finance. Its value proposition rests on three main features: reducing financing risk and incentive-balanced, integrated verification and valuation. Collectively, these features could make nature credit production more economically attractive to banks and bond issuers and reduce greenwashing risk, therefore making nature credit supply scalable.

With SAVINs, an opportunity to generate additional value is created by recognising the independently verified nature outcomes, delivered under sustainability-linked financial contracts, as sellable nature credits.

Recent experience with SLLs and SLBs demonstrates both the opportunities and persisting limitations of existing instruments. While contractual mechanisms for monitoring, verification, and financial incentives are established, cost and limited economic incentives continue to constrain wider adoption. SAVINs seek to address these limitations by generating additional value from the existing independently verified nature impact. For the nature credit market, SAVINs is intended to provide a credible framework that avoids the shortcomings evidenced in the voluntary carbon credit market.

# Appendix

## Use-of-proceeds versus performance-based instruments

Sustainable debt instruments fall into two broad families that operate on fundamentally different logics: use-of-proceeds instruments, to which green bonds and green loans belong, and performance-based instruments, including sustainability-linked bonds and sustainability-linked loans. Understanding how they differ is essential to understanding why SAVINs are built on the latter.

### Use-of-proceeds instruments: green bonds and green loans

Under a use-of-proceeds instrument, the defining commitment concerns what the money is spent on. The issuer or borrower undertakes to allocate the proceeds exclusively to eligible projects – for example renewable energy installations, energy-efficiency retrofits, clean transport, or biodiversity conservation.

Three features of this design matter for the present discussion. First, the commitment is at the project level, not the entity level: an issuer may finance an exemplary green project while its wider balance sheet and strategy remain unchanged. Second, the commitment is an input commitment – the obligation is discharged once the proceeds are allocated to eligible activities, irrespective of whether any intended environmental outcome materialises. Third, and critically, failure to deliver environmental performance generally carries no financial consequence. External review (second-party opinions, verification, impact reporting) is customary but a shortfall against expected impact does not alter the cost of the debt. The credibility of the instrument therefore rests on disclosure and reputation rather than on contractual enforcement. Neither the issuer nor the buyer of a green instrument has a real incentive to prove the ringfencing of proceeds was not as initially promised.

The overall market size for green use-of-proceeds types of instruments is limited to the volume of green activities as the instruments require the allocation of proceeds to green projects.

### Performance-based instruments: sustainability-linked bonds and loans

Performance-based instruments invert this logic. The proceeds of a sustainability-linked bond or loan are typically available for general purposes; what is constrained is not the use of the money but the future sustainability performance of the borrowing entity itself. The instrument's financial characteristics vary depending on whether the issuer or borrower achieves predefined sustainability performance targets (SPTs), measured against agreed key performance indicators (KPIs).

The characteristic mechanism is the coupon or margin adjustment. In the bond market, the standard structure is a coupon step-up: if the issuer misses its target at the observation date, the coupon increases, so underperformance of promised sustainability impact has a direct, priced cost. In the loan market, two-way margin ratchets are common: the interest margin steps down when targets are met and steps up when they are missed, creating financial incentives for target achievement and improved sustainability performance. The sustainability commitment as well as the implication for cost of debt adjustment are written into the debt contract as a covenant, and verification of performance is a contractual requirement[30].

This design has three consequences that mirror – and reverse – the features noted above for use-of-proceeds instruments. The commitment is entity-level, engaging the organisation's overall performance rather than a ringfenced project. It is a performance commitment: what is contracted is the achievement of a measured result, not the allocation of funds. And non-delivery is financially enforceable: the counterparty on the other side of the contract (investors in an SLB, the lending bank in an SLL) has a direct pecuniary stake in whether the target is genuinely met, which balances incentives around verification.

The potential market size of SLBs and SLLs is unlimited – in theory, every new loan and bond could be sustainability-linked.

## The two logics compared

Table 2 summarises the contrast. Each instrument serves its distinct purpose. For SAVINs, the performance-based approach is key.

For an in-depth academic discussion of how institutional investors can use sustainability-linked debt and refinancing decisions to influence corporate behaviour, see: *Institutional investor impact across asset classes: Exit, voice, and/or denial of unconditional (re)financing*[31].

[30] Alcentra (2023) *The Evolution Of Sustainability-Linked Loans In Direct Lending*, *Benefit Street Partners*. Available at: https://www.bspcredit.com/international/news-and-insights/insights/the-evolution-of-sustainability-linked-loans-in-direct-lending.pdf

[31] Hoepner, A. G. F., and F. I. Schneider. 2026. “Institutional Investor Impact Across Asset Classes: Exit, Voice, and/or Denial of Unconditional (Re)financing.” Corporate Governance: An International Review, 34(6), p. 1193–1218. https://doi.org/10.1111/corg.70055.

| Dimension | Use of proceeds (green bonds/loans) | Performance-based (SLBs/SLLs) |
| --- | --- | --- |
| **Object of commitment** | Allocation of proceeds to eligible green projects | Achievement of sustainability performance targets by the entity |
| **Level of commitment** | Project level | Entity level |
| **Use of funds** | Theoretically ringfenced and earmarked for eligible activities | General corporate purposes |
| **Link to cost of debt** | None: coupon/margin unaffected by environmental performance or disclosure | Direct: coupon step-up and/or margin step-down/up contingent on target achievement |
| **Consequence of non-delivery** | Reputational only | Financial (priced adjustment), legally enforceable as anchored in a covenant |
| **Incentive alignment** | Rests on disclosure and reputation | Counterparty has a pecuniary stake in genuine verification of target achievement |
| **Potential market size** | Limited to green activities | Unlimited |

*Table 2. Use-of-proceeds versus performance-based sustainable debt instruments*